\documentclass[letterpaper]{article} 
\usepackage{aaai2027}  
\nocopyright 
\usepackage[hyphens]{url}  
\usepackage{graphicx} 
\usepackage{natbib}  
\usepackage{caption} 
\usepackage{booktabs}
\usepackage{amsmath}
\usepackage{amssymb}
\usepackage{array}
\usepackage{multirow}
\newcommand{\targetscore}{\ensuremath{\mathcal{L}}}
\newcommand{\ci}[2]{{\footnotesize$[#1,#2]$}}
\newcommand{\sig}{$^{*}$}

\title{The Corrupted Yardstick: Clean References Can Mislead\\ Head Attribution under Audio-Pipeline Corruption}
\author{Tu Vo, Sheir A. Zaheer, Chan Y. Park}
\affiliations{
KC Machine Learning Lab\\
tuvv@kc-ml2.com, sheir@kc-ml2.com, chan.y.park@kc-ml2.com
}

\begin{document}
\maketitle

\begin{abstract}
Frozen contrastive audio--text models lose accuracy under acoustic noise, motivating training-free repairs that modify selected attention heads. Such methods depend on a diagnostic signal to identify which heads to intervene on. We compare two causal signals: a cross-modal signal based on each head's effect on the model's text-anchored true-class log-probability, and a unimodal signal based on whether head ablation restores similarity to a clean reference embedding.
Across 105 conditions, three complete 30-cell grids plus one 15-cell partial grid, text-score-selected repair performs better overall. Its advantage concentrates on a fragile backbone under codec, band-limiting, and resampling corruption; the signals are largely indistinguishable on healthy backbones and when the backbone performs near chance. We identify reference-path corruption as a contributing mechanism in a targeted failure cell: routing the reference around the corruption improves downstream repair by only $+0.61$ points and does not close the full gap, while two registered extensions are mixed. An access-matched control shows that ground-truth label access does not solely explain the result and is consistent with a cross-modal-anchor benefit. On noisy speech recognition the pattern holds for two Whisper-encoder audio LLMs but reverses on a Conformer-based Granite model, showing architecture dependence. Same-path references can silently become unreliable, but neither a text anchor nor trusted rerouting is universally superior across architectures and tasks.
\end{abstract}

\section{Introduction}
Contrastive audio--text models such as CLAP classify sounds zero-shot by comparing an audio
embedding against text prototypes. Under additive noise, reverberation, or a degraded delivery
pipeline, accuracy collapses. Because these models are deployed frozen, a line of recent
work repairs them at inference time by intervening on attention heads inside the encoder
\citep{textspan,aat,headpursuit,mags}. Every intervention of this family, whatever its
operator (ablation, rescaling, projection), rests on an upstream decision: \emph{which heads},
chosen by \emph{which diagnostic signal}.

\begin{figure*}[t]
\centering
\includegraphics[width=\textwidth]{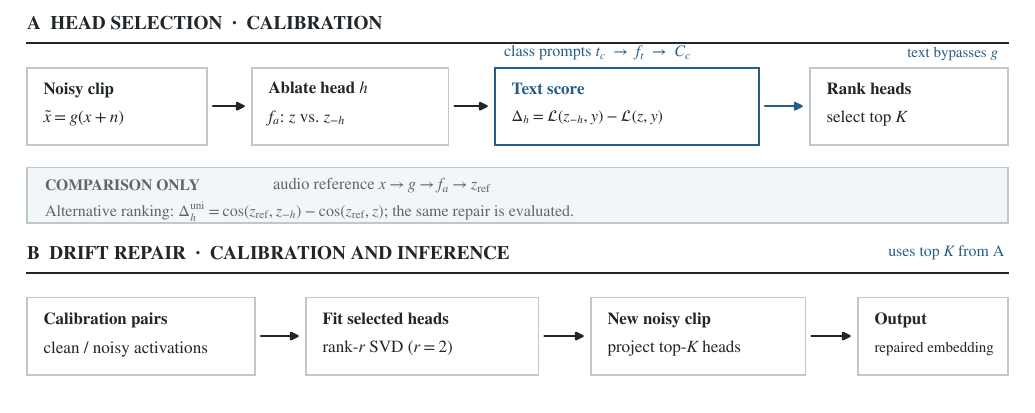}
\caption{\textbf{Head selection and drift repair.}
\textbf{(A)} On labeled calibration clips, we encode each noisy clip with head $h$ active and ablated.
We rank heads by how much ablation raises the true-class log probability against text prototypes,
which bypass the audio pipeline. The gray strip shows the comparison signal: it ranks the same
heads by their change in similarity to a clean-audio reference encoded through that pipeline.
\textbf{(B)} For the selected top $K$ heads, we fit rank-2 drift directions from paired clean and
noisy activations. At inference, we project those directions out when encoding a new noisy clip.
We use the same repair operator to compare the two rankings.}
\label{fig:method}
\end{figure*}

Two causal signals compete for that role. The first is unimodal and cheap: ablate a head and ask
whether the noisy embedding moves closer to a \emph{clean reference} embedding of the same
clip, using no labels and no text tower. The second is cross-modal: ablate a head and measure the change in
the model's true-class log-probability against its text prototypes. On clean benchmarks the
two agree (per-head ranking correlation $\rho\!\approx\!0.7$) and either works. This paper asks
the question deployment forces: \textbf{which signal can you trust when the audio pipeline itself
is degraded?} Figure~\ref{fig:method} isolates the difference: the text anchor bypasses the
audio pipeline, whereas the unimodal reference does not.

\begin{figure}[t]
\centering
\includegraphics[width=1.01\columnwidth]{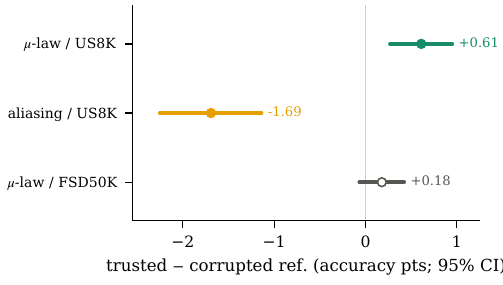}
\caption{\textbf{Registered trusted-reference interventions are mixed.} Exactly paired
trusted-minus-corrupted-reference changes in unimodal repair: $\mu$-law/US8K $+0.61$
\ci{+0.27}{+0.95}, aliasing/US8K $-1.69$ \ci{-2.25}{-1.14}, and
$\mu$-law/FSD50K $+0.18$ \ci{-0.07}{+0.42}. The first isolates reference-path
corruption as a contributing mechanism in that cell, but rerouting is not a universal remedy.}
\label{fig:mechanism}
\end{figure}

Our findings, established across 105 backbone$\times$pipeline$\times$dataset conditions (a
complete 90-cell grid over three backbones, five pipeline conditions, and six benchmarks
spanning six task families, plus a 15-cell sub-grid on a fourth backbone; the six evaluation
splits total $28{,}106$ unique clips, with every cell evaluating its full split) with paired
per-clip bootstrap confidence intervals
(Table~\ref{tab:paired}):
\begin{itemize}
\item \textbf{Text-score selection is better on average in the CLAP grid;} no
backbone- or corruption-level pooled comparison significantly favors unimodal selection.
\item \textbf{The advantage concentrates on a fragile backbone under pipeline corruption,}
gated by task competence (Figure~\ref{fig:gating}).
\item \textbf{A targeted intervention identifies reference-path corruption as a contributing mechanism in one cell, with mixed registered extensions} (Figure~\ref{fig:mechanism}).
\item \textbf{Observational signals do not find the vulnerable heads} ($\rho\!\le\!0.24$).
\end{itemize}

The asymmetry's \emph{direction} replicates beyond audio: on CLIP under image-pipeline corruptions
the text score is positive in 11/12 conditions while the unimodal signal is erratic. Audio-LLM
results are mixed across architectures. The repair itself, per-head drift-subspace projection
, retires the $K$-fragility of hard ablation.

\noindent\textbf{Contributions.}
\begin{itemize}
    \item A paired, CI-backed comparison of two causal head-attribution signals across 105
conditions on complete evaluation splits, showing that text-score selection is stronger on average in
this grid, together with explicit negative cells and a descriptive competence gradient.
    \item A targeted causal case study showing that reference-path corruption can produce this
instability, with mixed registered rerouting extensions and a pseudo-label control showing that
ground-truth label access does not solely explain the result.
    \item Evidence that observational shortcuts fail, that vulnerable heads are corruption-specific,
and that transfer is directional in CLIP but architecture-dependent in audio LLMs.
\end{itemize}

\section{Related Work}
\textbf{Head-level interventions in multimodal models.}
TextSpan \citep{textspan} decomposes CLIP's image representation across heads and ablates
manually-labeled spurious heads; follow-ups extend the decomposition beyond CLIP
\citep{vitsbeyond}. AAT \citep{aat} suppresses CLIP heads selected by a genetic search whose
fitness is a contrastive margin (the closest prior on the margin axis), but the margin there
is an \emph{optimization objective} for a fixed head subset on clean data, not a per-head causal
attribution signal, and no corruption setting or rival-signal comparison appears. Others probe and rescale heads via sparse decomposition \citep{headpursuit}, hard-zero ViT
heads for OOD gains \citep{nicolicioiu}, score heads by logit-lens decompositions
\citep{ltc,dmas}, or compare clean and noise-corrupted activations to identify vulnerable
heads \citep{dmas}; or ablate heads found by gradient or attention-mass scores
\citep{typocircuit,dyslexify}.
None of these (i)~uses causal change in a text-anchored target score as the attribution signal itself,
(ii)~operates in an input-pipeline-corruption threat model, or (iii)~compares the reliability of
competing attribution signals, the subject of this paper. MAGS \citep{mags} selects LLM heads
by correlational AUROC for an error subspace; we include its recipe in our battery and find the
correlational signal fails in our setting.

\textbf{Training-free robustness for frozen audio--text models.}
Inference-time defenses for frozen CLAP operate at the readout: text-derived score adjustments
\citep{das}, transductive readout re-estimation \citep{transclip}, test-time class-statistic
adaptation \citep{emotta}, and prompt-side corrections \citep{acevedo}; BATCLIP \citep{batclip}
argues unimodal test-time \emph{adaptation} is insufficient for CLIP under corruption, a
training-level cousin of our diagnostic-level finding. Gradient TTA \citep{tent} collapses or
no-ops on frozen zero-shot CLAP, and speech enhancement front-ends destroy general sound events
(see supplement). Our diagnostic and repair operate at the \emph{encoder} level,
work per-clip without test-set statistics, and compose additively with transductive readouts.

\textbf{Causal attribution methods.}
Activation and attribution patching \citep{attpatch}, automated circuit discovery \citep{acdc},
inference-time intervention \citep{iti}, and logit-lens analyses attribute components to a
\emph{unimodal task loss}. Our objective is a cross-modal target score of a frozen two-tower model,
and our subject is not a new patching estimator but the \emph{reliability} of the attributed
signal when the input pipeline itself is corrupted, a failure axis unimodal-task attribution
does not encounter.

\section{Method: Text-Score Attribution and Drift Repair}
\textbf{Setup.} A frozen two-tower model scores audio $x$ against class prompts
$\{t_c\}$ by cosine similarity of embeddings $z=f_a(x)$, $C_c=f_t(t_c)$. Under a noise model
$\tilde{x}=\mathrm{pipe}(x+n)$, zero-shot accuracy drops. All calibration uses a small labeled
set (ESC-50, 250 clips, DEMAND noise at 0\,dB) passed through the \emph{same} pipeline as
deployment audio.

\vspace{1mm}
\textbf{Cross-modal target-score attribution.} For each attention head $h$ we ablate its output slice
at the attention out-projection and measure the causal effect on the true-class log-probability
\begin{equation}
\targetscore(z,y)=\tfrac{\cos(z,C_y)}{\tau}-\log\!\sum\nolimits_{c}\exp\!\big(\tfrac{\cos(z,C_c)}{\tau}\big),
\end{equation}
$\Delta_h=\mathbb{E}\big[\targetscore(z^{\text{ablate}(h)}_{\text{noisy}},y)-\targetscore(z_{\text{noisy}},y)\big]$.
This is the historical objective used to generate all 105 primary cells: it is a log-softmax
score, not the true-class score minus the strongest non-target score. Legacy artifact filenames
abbreviate it as ``margin.'' We make no claim that the two objectives yield equivalent
head rankings.
Heads with large positive $\Delta_h$ carry corruption damage into the embedding.

\vspace{1mm}
\textbf{The unimodal rival.} The cheaper signal replaces the text anchor with a clean reference:
$\Delta^{\text{uni}}_h=\mathbb{E}\big[\cos(z_{\text{clean}},z^{\text{ablate}(h)}_{\text{noisy}})-
\cos(z_{\text{clean}},z_{\text{noisy}})\big]$. In deployment, $z_{\text{clean}}$ is itself encoded
through the same pipeline: the practitioner has no other clean reference.

\vspace{1mm}
\textbf{Repair.} For the top-$K$ heads of a ranking we compute the rank-$r$ SVD ($r{=}2$) of
the per-head clean$\to$noisy activation drift on the calibration set and project it out at
inference ($K\!\in\!\{10,20,40\}$). Unlike hard head ablation, which inverts to significantly
\emph{negative} at over-aggressive $K$ (e.g., M2D: $+1.95$ at $K{=}5$ but $-3.80$ at $K{=}10$)
, rank-$r$ projection removes only the $\sim\!2$ noise-carrying dimensions of a
$\sim\!32$-dimensional head and degrades gracefully when over-applied, which is what makes a
fixed operator usable across every ranking we compare. The repair is held fixed across all
compared rankings; \emph{only the head-scoring signal varies}.

\vspace{1mm}
\textbf{Audio LLMs.} The same construction transfers to generative models: the anchor becomes
the teacher-forced transcript log-likelihood, attributed over encoder heads with a
coarse-to-fine scan and evaluated on LibriSpeech ASR.

\section{Experimental Setup}
\textbf{Backbones.} The main grid uses four audio--text backbones: GLAP \citep{glap}
(Dasheng ViT tower, SONAR text, the fragile backbone), two LAION-CLAP
\citep{laionclap,clap} HTSAT/Swin variants, the music+speech checkpoint (CLAP-MS) and the
general checkpoint (CLAP-G), and the original Microsoft CLAP \citep{clap} (HTSAT-tiny;
its per-clip embedding path is slow, so it covers a three-benchmark sub-grid: GTZAN, NSynth,
RAVDESS). Supporting analyses also use M2D-CLAP \citep{m2dclap} (ViT-MAE) and Cacophony (AudioMAE ViT + causal RoBERTa; its
fused attention is handled by an explicit-attention rewrite verified to reproduce the baseline
exactly). Vision: CLIP ViT-L/14 \citep{clip}. Audio LLMs: Qwen2-Audio-7B \citep{qwen2audio} and
Voxtral-Mini-3B \citep{voxtral}, which share the Whisper-large-v3 encoder geometry
($32$ layers $\times\,20$ heads, head-dim $64$); we hook each layer's output projection
identically for both. We additionally test IBM Granite 4.0 1B Speech, whose Conformer-based
encoder provides a non-Whisper architecture. All models are frozen throughout.

\textbf{Corruptions.} Two independent axes, mirroring deployment. The five pipeline settings
are clean, 8-bit $\mu$-law codec round-trip, 4\,kHz low-pass filtering, amplitude clipping,
and decimate--hold aliasing. \emph{Environmental noise} is a separate SNR axis:
DEMAND \citep{demand} recordings mixed at SNR $\{0,6,10\}$\,dB (plus MUSAN \citep{musan}, babble, white
noise, and real reverberant impulse responses in the specificity study). The four non-clean
pipeline corruptions apply to everything the encoder hears, calibration references included:
the low-pass uses an order-8 Butterworth filter and clipping uses 30\% peak. Vision analogs:
JPEG quality-10, nearest-neighbor
resize, Gaussian blur, with noise at native resolution per the CIFAR-C/ImageNet-C conventions \citep{hendrycks}.

\textbf{Datasets.} Calibration always uses ESC-50 \citep{esc50}. Evaluation spans six task
families: all $8{,}732$ clips of UrbanSound8K \citep{us8k} (urban events), the full
$10{,}231$-clip FSD50K evaluation set \citep{fsd50k} (200-class general tagging; multilabel,
scored as top-1-in-labels over the full vocabulary), the $999$ readable GTZAN clips
\citep{gtzan} (music genre; one standard corrupted file excluded), the official $2{,}968$-clip
TAU Urban Acoustic Scenes 2020 fold-1 evaluation split \citep{tau} (real scene recordings), the
complete $4{,}096$-clip NSynth test split \citep{nsynth} (instrument families), and an untouched
$1{,}080$-clip RAVDESS \citep{ravdess} speech-emotion split. RAVDESS prompts were selected on
actors 1--6 (360 clips) and then frozen separately for each backbone; evaluation uses actors
7--24, with no actor or filename overlap. The six evaluation splits total $28{,}106$ unique
clips. Every cell evaluates its complete split. The vision study
uses ImageNetV2 \citep{imagenetv2}, Oxford-IIIT Pets \citep{pets}, and CIFAR-100
\citep{cifar100}.

\vspace{1mm}
\textbf{Protocol.} Calibration uses ESC-50 (250 stratified clips for rankings, 500 for drift
subspaces; DEMAND at 0\,dB) passed through the same pipeline condition as evaluation; test
noise is DEMAND at SNR $\{0,6,10\}$\,dB from a fixed, seeded chunk pool, deterministic per clip
and identical across every compared condition. Every cell reports the mean over these SNRs with
a 95\% paired percentile bootstrap over clips ($5{,}000$ resamples shared across SNRs and
signals). Per-dataset aggregates pool cells clip-paired (all cells of a dataset share its
clips); cross-dataset aggregates use a two-level (cell, then clip) bootstrap alongside a
\emph{dataset-cluster} interval (resample datasets, then clips) that treats the dataset, not
the cell, as the exchangeable unit; for every headline claim we quote the \emph{wider} of the
two. This two-level approach guards against overconfidence when the number of top-level
units (datasets) is small, since a plain clip-level bootstrap would ignore between-dataset
variability \citep{cluster-bootstrap}. Pipelines
are a fixed design factor: per-dataset CIs quantify clip uncertainty, not pipeline sampling.
For the one condition whose magnitude we found sensitive to the noise draw
(HTSAT band-limiting on US8K) we report three independent noise-realization replicates. Rankings
for text score and consistency come from the same ablation passes; \emph{random} is a seeded
permutation over all heads. Sanity gates precede every experiment: published-number reproduction
for each backbone (e.g., CLIP-L $74.4\%$ CIFAR-100; GLAP FSD50K mAP within a point of its published $40.9$ under its official
prompt) and a hook-liveness check (ablating all heads must drop accuracy to chance).

\section{Which Signal Is More Reliable?}
Both causal signals usually help, with the text score having the higher mean and the better floor
at a modestly wider spread (see supplementary material).

\begin{table}[t]
\centering
\footnotesize
\setlength{\tabcolsep}{1.5pt}
\begin{tabular}{lrr}
\toprule
Cell group & $\Delta^{\text{text}}\!-\!\Delta^{\text{unimodal}}$ & ds-cluster \\
\midrule
\textbf{GLAP corr.} (18) & $+1.05$\sig{} \ci{+0.34}{+1.75} & \ci{+0.06}{+2.07}\sig{} \\
GLAP corr.+clip (24) & $+0.83$\sig{} \ci{+0.25}{+1.40} & \ci{-0.02}{+1.67}\phantom{\sig} \\
GLAP pooled (30) & $+0.80$\sig{} \ci{+0.34}{+1.28} & \ci{+0.07}{+1.52}\sig{} \\
CLAP-MS pooled (30) & $+0.04$\phantom{\sig} \ci{-0.30}{+0.43} & \ci{-0.31}{+0.53}\phantom{\sig} \\
CLAP-G pooled (30) & $+0.30$\phantom{\sig} \ci{-0.02}{+0.66} & \ci{+0.06}{+0.54}\sig{} \\
MS-CLAP pooled (15) & $+0.36$\phantom{\sig} \ci{-0.01}{+0.77} & \ci{-0.03}{+0.78}\phantom{\sig} \\
\textbf{all cells, pooled} (105) & $+0.38$\sig{} \ci{+0.18}{+0.60} & \ci{+0.15}{+0.62}\sig{} \\
\bottomrule
\end{tabular}
\caption{\textbf{The head-to-head test in the primary CLAP grid.}
Paired per-clip difference of the two signals' repair (fixed
$K{=}20$; positive favors the text score; $5{,}000$ resamples; per-benchmark values in
Figure~\ref{fig:asymmetry}). Pooled rows use a two-level cell-then-clip bootstrap, with the
\emph{dataset-cluster} interval (resample datasets, then clips) in the last column. ``GLAP corr.''\ pools $\mu$-law, band-limit, and aliasing; the all-corruptions row shows the
claim is not sensitive to that grouping.}
\label{tab:paired}
\end{table}

MS-CLAP covers a 15-cell sub-grid over GTZAN, NSynth, and RAVDESS because its embedding
pipeline is slower; the remaining 15 cells of a complete four-backbone factorial were not
evaluated. Its results are reported separately rather than imputed.

\begin{figure}[t]
\centering
\includegraphics[width=\columnwidth]{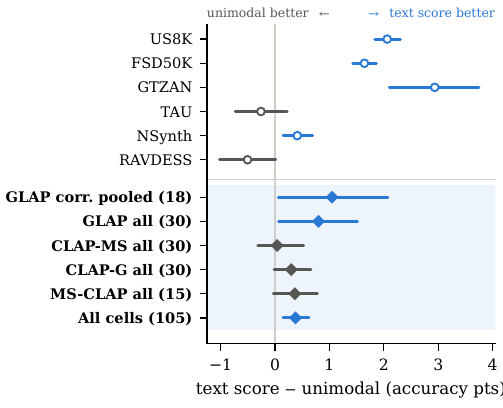}
\caption{\textbf{The asymmetry at a glance.} Paired text-score$-$unimodal difference across
the 105-cell grid, grouped as in
Table~\ref{tab:paired} (fixed $K{=}20$; pooled rows show the wider of the cell-then-clip and
dataset-cluster CIs; blue = CI
excludes zero). The GLAP-corruption advantage is significant on the four benchmarks where GLAP
has usable competence and pools positive over all six; no pooled group favors the unimodal
signal.}
\label{fig:asymmetry}
\end{figure}

Separate confidence intervals per method (see supplementary material) show both causal signals are
usually positive, but they do not test whether one is \emph{better} than the other. The direct
test is the paired per-clip difference (Table~\ref{tab:paired}), computed over all 105
backbone$\times$pipeline$\times$dataset conditions. Three findings.

\textbf{(1) Text-score selection wins on average in this grid; none of the reported
backbone- or corruption-level pooled comparisons significantly favors the unimodal signal.}
Pooled over all 105 cells the paired difference is $+0.38$ \ci{+0.18}{+0.60} (dataset-cluster
\ci{+0.15}{+0.62}); the average is diluted by three healthy backbones where both signals
perform similarly and the fragile backbone where both fail near chance. Conditioning on
backbone and pipeline, the advantage grows to $+1.05$ \ci{+0.06}{+2.07} on the fragile
backbone under delivery corruptions and to $+3.13$ under heterogeneous noise. Per benchmark,
RAVDESS favors unimodal when pooled over GLAP and CLAP-MS ($-0.34$ \ci{-0.59}{-0.09}), but
not over the complete three-backbone grid ($-0.18$, n.s.). The per-cell tally at the fixed
operating point is 43 cells significantly text-score-better, 45 n.s., and 17 significantly
unimodal-better. Under a global null, approximately five nominally significant intervals would
be expected at the 5\% level, and
borderline cells flip under reseeding, so we rest no claim on any single cell.

\textbf{(2) The advantage concentrates on the fragile backbone under pipeline
corruption.} Split by backbone, the pooled difference is $+0.80$ \ci{+0.07}{+1.52} on
GLAP versus $+0.04$ (n.s.) on CLAP-MS. CLAP-G has a positive point estimate of $+0.30$,
but is inconclusive under the wider interval \ci{-0.02}{+0.66}; the original MS-CLAP is
$+0.36$ (n.s.). ``Fragile'' is a descriptive label,
not a prediction; the limitations return to this. On GLAP under the three
resolution-destroying delivery corruptions ($\mu$-law, band-limit, aliasing; amplitude clipping
reported separately in Table~\ref{tab:paired}) the pooled difference is $+1.05$
\ci{+0.06}{+2.07}, significant individually on four of six benchmarks (US8K
$+2.06$\sig, FSD50K $+1.64$\sig, GTZAN $+2.94$\sig, NSynth $+0.41$\sig). Including
amplitude clipping gives $+0.83$ but its wider dataset-cluster interval crosses zero
\ci{-0.02}{+1.67}.

\begin{figure}[t]
\centering
\includegraphics[width=1.01\columnwidth]{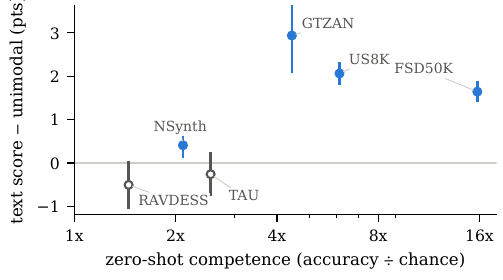}
\caption{\textbf{Where the advantage lives: competent regimes.} Per-benchmark
GLAP-corruption paired difference (95\% CI) against
GLAP's zero-shot competence (base accuracy $\div$ chance, log scale). The text-score advantage is
large and significant where the backbone's target scores carry task signal and collapses to zero, 
not to a loss, in the near-chance regime.}
\label{fig:gating}
\end{figure}

\textbf{(3) The advantage follows a descriptive competence gradient.}
The two benchmarks whose aggregates sit at zero are those where GLAP has the least
zero-shot competence (Figure~\ref{fig:gating}): TAU ($-0.26$ n.s.; base $2.5\times$ chance)
and RAVDESS ($-0.50$ n.s.; base $1.4\times$ chance under the actor-disjoint prompt
protocol). The gate is a gradient, not a threshold: at $2.1\times$ chance (NSynth) the advantage survives but
is small ($+0.41$\sig), from ${\sim}4\times$ up it is large ($+1.6$ to $+2.9$), and TAU at
$2.5\times$ is additionally $K$-local and protocol-confounded (below). The reading
is mechanistic: text-score attribution scores heads by their effect on class evidence, so where the
model's target scores carry little task signal, \emph{no} attribution signal works, the paired
differences there are a fraction of a point in either direction, and the text score's worst
cell (GLAP band-limiting on TAU, $-2.04$ below no-repair) sits in this regime
and is
class-concentrated (two of ten scenes) and $K$-local (the paired difference is significantly
\emph{positive} at $K{=}10$). Competence can be estimated from a small labeled sample of the
target task before deploying either signal; since the gradient is described on the same six datasets that suggested it, we treat it as a
descriptive regularity awaiting prospective validation; the competence gate is not yet an
actionable predictor. One protocol caveat is that TAU's scene classes overlap the DEMAND noise environments, so
added ``noise'' can inject class evidence (internally valid because all signals see identical
mixtures).

\vspace{1mm}
\textbf{Pilot findings not retained.} A 400-clip US8K pilot overstated variance differences and a
band-limiting failure (see supplement for details).

\vspace{1mm}
\textbf{Robustness checks.} The unimodal collapse reproduces under a deliberate aliasing
corruption with the same outcome on GLAP. The asymmetry strengthens under heterogeneous noise:
calibrating and testing on a five-corpus mixture (DEMAND, MUSAN, babble, white, music) yields
$+3.13$ \ci{+1.55}{+5.16} pooled, $1.8\times$ the matched single-corpus value, with 10 of
12 cells individually significant; heterogeneous noise makes the corrupted reference \emph{less}
trustworthy, as the mechanism predicts.

Both causal signals carry real head-level information: the random control is
strongly \emph{negative} where they help most (GTZAN $-9.6$ to $-11.6$; FSD50K $-2.0$ to
$-4.3$). A registered three-seed GLAP battery regenerating rankings, drift subspaces, and noise
draws on the full US8K/FSD50K/GTZAN splits supports the aggregate result: the equal-weight
text-score advantage over the nine fixed pipeline--dataset cells is $+2.93$ points
\ci{+2.59}{+3.24} when resampling three complete seeds and then clips within each fixed cell.
Only three top-level seeds are available. Eight of nine cell intervals are positive;
only band-limit/GTZAN is inconclusive ($+0.31$ \ci{-0.97}{+1.55}).

\textbf{Pseudo-label control.} Text-score selection uses labels; the unimodal
signal does not. An access-matched control, \emph{pseudo-label} text-score selection, which
replaces the label with the model's own noisy-clip prediction and is thus equally label-free, 
still yields $+3.23$ \ci{+2.82}{+3.62} on GLAP $\mu$-law (full US8K; labeled score $+3.56$)
where the unimodal signal is $+1.02$ \ci{+0.75}{+1.27}. Ground-truth label access therefore
does not solely explain the result; the control is consistent with a cross-modal-anchor benefit.

\section{Mechanism: The Corrupted Reference}

\begin{figure*}[t]
\centering
\includegraphics[width=0.49\textwidth]{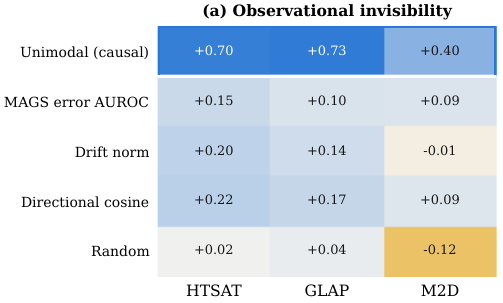}\hfill
\includegraphics[width=0.49\textwidth]{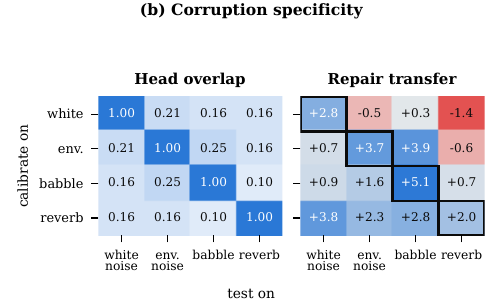}
\caption{\textbf{Causal attribution reveals structure that observational shortcuts miss.}
\textbf{(a)} Spearman correlation with the causal text-score ranking on clean pipelines; only the
causal unimodal signal tracks it, while every observational score remains at
$\rho\!\leq\!0.24$. \textbf{(b)} Corruption-specific attribution on HTSAT/US8K. Different
corruptions select largely disjoint top-40 head sets (mean off-diagonal Jaccard $0.17$), and
matched calibration (outlined diagonal, mean $+3.40$) beats mismatched calibration
($+1.21$).}
\label{fig:diagnostics}
\end{figure*}

Why can the unimodal signal fail? Its objective is
$\cos(z_{\text{clean}},z^{\text{ablate}}_{\text{noisy}})$, and under a degraded pipeline the
reference $z_{\text{clean}}$ is encoded through the \emph{same} degradation as the audio it is
meant to diagnose. In the GLAP/$\mu$-law/US8K cell, granting a \emph{trusted} clean-path
reference restores ranking agreement ($0.371\!\to\!0.733$) and improves repair by $+0.61$
points \ci{+0.27}{+0.95} in an exactly matched rerun. Registered replications show that this
workaround is not universal: on aliasing/US8K it reduces repair by $-1.69$ points
\ci{-2.25}{-1.14}, while on $\mu$-law/FSD50K the change is $+0.18$
\ci{-0.07}{+0.42}. All three comparisons pass exact clip, target, base-prediction, SNR, seed,
and protocol checks before paired subtraction. The favorable rerouting result therefore
identifies reference-path corruption as a contributing mechanism in one failure cell, not the
sole explanation or a guaranteed global repair; its $+0.61$-point improvement does not close the
full gap to the text-score repair. More generally, a corrupted reference can accidentally remain aligned with the damage
one wants to remove. We observe this under identical band-limiting,
GLAP's corrupted reference is rendered uninformative while HTSAT's remains useful on US8K (its
best unimodal cell there, $+3.31$) yet turns \emph{harmful} on FSD50K and TAU ($-1.46$, $-2.00$):
the same backbone, same corruption, opposite outcome depending on the data. Architecture- and
dataset-dependent failures make the signal difficult to deploy safely without target-specific
validation.

The text-anchored score is exempt from this particular path failure \emph{by construction}: its anchor lives in the
text tower, which no audio-pipeline corruption can reach.

\textbf{Threat model, and when the workaround applies.} A trusted path changes the ranking, but
our mixed replications show that it should be validated rather than assumed beneficial. When the
corruption is inherent to acquisition (a fixed microphone, an on-device codec, or a
bandwidth-limited channel), no clean-path reference of the deployed audio exists. The text anchor
sidesteps that availability problem because it never touches the audio pipeline, but its ranking
must likewise be checked on the target architecture and task.

\vspace{1mm}
\textbf{Observational signals do not find these heads, and the heads are corruption-specific.}
We score every head by activation-drift magnitude, directional stability, OV-circuit weight norms,
and MAGS error-AUROC; all sit at $\rho\!\le\!0.24$ and downstream repairs are near zero or
destructive (Figure~\ref{fig:diagnostics}a). Attribution run separately per corruption
type selects largely disjoint head sets (Jaccard $0.17$), and matched repair beats mismatched
by $+2.2$ points (Figure~\ref{fig:diagnostics}b), distinct failure modes, not a generic
``noise subnetwork.''

\section{The Repair in Context}
Although our subject is the diagnostic signal, the resulting repair is positive on both US8K
and FSD50K in a contextual comparison with inference-time alternatives (supplement). That table
is not operator-matched: our rank-2 projection is compared with methods including hard head
suppression, so it does not isolate ranking quality. The speech-enhancement front end lowers
US8K and FSD50K accuracy by 52 and 30 points, respectively. For frozen zero-shot CLAP,
entropy-minimization TTA collapses or has no effect.

\section{Beyond CLAP: Vision and a Generative-Audio Probe}

\textbf{CLIP.} Porting the battery to CLIP ViT-L/14 (ImageNetV2, Oxford-IIIT Pets, CIFAR-100;
JPEG-Q10, nearest-resize, blur) replicates the asymmetry's \emph{direction}: text-score attribution
is positive in 11 of 12 testbed$\times$pipeline conditions, while the unimodal signal is erratic
and fails precisely on distribution-shifted inputs. On in-distribution photographs (Pets) the
two signals agree ($\rho\,0.45$--$0.79$) and tie. Effect sizes are modest; we report vision as
directional support.

\begin{table}[t]
\centering
\scriptsize
\setlength{\tabcolsep}{2.5pt}
\begin{tabular}{lrr}
\toprule
Noisy ASR (WER pts, $\downarrow$) & Voxtral & Qwen2-A. \\
\midrule
base (babble@0\,dB$+\mu$-law) & $27.5$ & $84.4$ \\
$\Delta$ text-score-selected (ours) & $-0.4$\phantom{\sig} & $-6.9$\sig{} \\
$\Delta$ unimodal-selected & $+4.2$\sig{} & $+2.7$\sig{} \\
$\Delta$ random & $+2.5$\sig{} & $-0.3$\phantom{\sig} \\
\midrule
paired: text$-$unimodal & $-4.6$\sig{} \ci{-6.2}{-3.0} & $-9.6$\sig{} \ci{-11.8}{-7.4} \\
paired: unimodal$-$random & $+1.7$\sig{} \ci{+0.1}{+3.4} & $+3.0$\sig{} \ci{+1.1}{+4.8} \\
\bottomrule
\end{tabular}
\caption{\textbf{Whisper-family audio LLMs show the same direction.}
Change in LibriSpeech word error rate when the top-16 heads chosen by each signal are ablated
(WER counts errors, so negative change = better transcription; $n{=}500$ test utterances
disjoint from the 100 self-calibration utterances). Ablating
unimodal-selected heads hurts \emph{more than random}; text-score-selected intervention is
harmless (Voxtral) or a real repair (Qwen2-Audio). Qwen's absolute WER is inflated by
commentary-style output, identical across arms. \sig: 95\% utterance-bootstrap CI excludes zero.}
\label{tab:llm}
\end{table}

\textbf{Audio LLMs on their native task.} The text-anchored score transfers to generative audio models:
the anchor becomes the teacher-forced log-probability of the reference transcript, attributed
over encoder heads, with the unimodal rival unchanged. We evaluate \emph{speech recognition}
on LibriSpeech test-clean \citep{librispeech} under babble at $0$\,dB plus the $\mu$-law
pipeline. On the two Whisper-family models (Table~\ref{tab:llm}), ablating unimodal-selected
heads damages transcription \emph{more than random ablation} while text-score-selected intervention
is harmless on Voxtral and a real repair on Qwen2-Audio. A completed non-Whisper replication on
IBM Granite 4.0 1B Speech reverses the comparison: corrupted baseline WER is $30.44$,
text-score-selected ablation yields $31.04$, and unimodal-selected ablation yields $29.19$
(paired text-minus-unimodal $+1.85$ WER, 95\% CI \ci{+0.29}{+3.71}); random ablation yields
$33.43$, significantly worse than unimodal (\ci{-8.09}{-1.21}). An explicit engineering gate
ablating all 128 Granite encoder heads on 100 test utterances raises WER from $32.36$ to
$296.89$ (paired damage $+264.53$, \ci{+210.93}{+320.61}), confirming that generation
traverses a load-bearing hooked path. Thus the audio-LLM result is architecture-dependent, not
a general replication. On cross-modal
\emph{retrieval} (Clotho \citep{clotho}, $1{,}045$ clips, $\mu$-law), repair effects are small:
the causal signals tie and beat random on the fragile backbone.

\section{Limitations}
Effect sizes are moderate (single digits); the contribution is reliability and mechanism,
not peak gain. Grid results use the a-priori $K{=}20$; the worst TAU cell shows the paired
outcome can be $K$-local. The primary grid uses true-class log-probability, not a
top-competitor margin. In a compatibility pilot the two rankings had Spearman $\rho=0.67$ but
only $0.43$ top-20 Jaccard overlap, so these results must not be interpreted as validating
top-1-margin attribution. Trusted-reference rerouting has mixed results across its three
registered cells, so it is a mechanism intervention for the original $\mu$-law/US8K failure,
not a universal workaround. Zero-shot prompts were
screened per dataset on labeled clean audio, which is optimistic relative to strict zero-shot.
For RAVDESS this screen is actor-disjoint from evaluation; other task prompts were not selected
on held-out development splits. Cross-dataset pooled intervals rest on six top-level clusters; a plain
$t$-interval over the six per-benchmark GLAP-corruption effects spans $[-0.4,+2.5]$, so the
claim we defend is significance on four of six benchmarks plus a positive pooled estimate, not
population-level generalization. No multiple-comparison correction is applied at the cell level;
under a global null, approximately five nominally significant intervals would be expected at the
5\% level, and all formal claims rest on pooled
aggregates rather than individual cells. On TAU, DEMAND environments
overlap scene classes, making added noise partially class-informative. On audio LLMs, encoder-side
repair is gated by encoder-side damage: on the MMAR reasoning benchmark \citep{mmar}, both
signals are null. The vision replication is directional, with several cells inside the noise
floor. The repair operator assembles known primitives; our claims concern the \emph{diagnostic
signal}, not the operator. Finally, we have no predictor of \emph{which} backbones are fragile
, only the demonstration that fragility exists, is mechanistic, and is silent.

\section{Practical Recommendations}

The preceding analysis yields three operational guidelines for practitioners
who must diagnose or repair a frozen multimodal model under audio-pipeline
degradation. Each rule follows from the observed conditional reliability of
the compared diagnostic signals:

\noindent\textbf{(i) Treat a same-path reference as potentially unreliable.}  When the
audio delivery pipeline is degraded (codec, resampling, band-limiting,
background noise), any diagnostic signal that routes the clean reference
through that pipeline, unimodal consistency, clean-reference
similarity, or self-calibration against a pipeline-corrupted echo, 
may rank heads poorly. A trusted clean path is a candidate alternative, not a guaranteed fix:
our replications yields one win, one loss, and one tie. Compare it against a
pipeline-independent anchor and validate the choice on the target architecture and task.

\noindent\textbf{(ii) Verify backbone competence before investing in head-level
diagnostics.}  The diagnostic signals carry information only where the
backbone is already partially competent.  On backbones whose zero-shot
accuracy sits near chance, or on tasks that are not encoder-bottlenecked
(as with the MMAR reasoning benchmark for audio LLMs), neither text score
nor unimodal signals are distinguishable from random and no head-level
repair helps.  A quick competence check, zero-shot accuracy on a held
clean split, screens for this condition at negligible cost and saves
the effort of running the full diagnostic battery.

\noindent\textbf{(iii) Match noise type to head set.}  The heads that attribution
flags under one corruption type are only
weakly overlapping with those flagged under another (Jaccard $0.17$),
and a matched repair outperforms a mismatched one by $+2.2$ points.
In deployment settings where the noise type is known or estimable,
build the head set from the matching calibration corpus; where it is
not, fall back to the pooled set but accept that a single universal
head set is a compromise.

\section{Conclusion}
Every head-level repair of a frozen multimodal model begins with a diagnostic signal. Across
105 fixed-design conditions comprising three complete 30-cell backbone grids and one
three-benchmark 15-cell partial grid (six complete evaluation splits and six task families),
attribution against the model's text anchor is better on average in the primary grid; none of the
reported backbone- or corruption-level pooled comparisons significantly favors unimodal selection.
The gap concentrates on a
fragile backbone under realistic delivery corruption. A targeted rerouting intervention shows
that reference-path corruption contributes to one failure cell, while registered extensions
show that rerouting is not a universal remedy. The effect is conditional: where the
backbone lacks competence (or, on LLMs, where the task is not encoder-bottlenecked), target scores
carry no signal and no attribution method works; full-scale evaluation also obliged
us to retract a subset-level variance claim and a prompt-artifact finding. As frozen models are increasingly repaired in
deployment, the caution is about the yardstick as much as the operator: validate both same-path and
pipeline-independent anchors on the target architecture and task.

\clearpage
\bibliography{aaai2027}

\end{document}